\documentclass[%
 reprint,
 amsmath,amssymb,
 aps,
 prl
]{revtex4-2}
\usepackage{CJK}
\usepackage{array}[=2016-10-06]
\usepackage[unicode=true]{hyperref}
\usepackage{orcidlink}

\usepackage{graphicx}
\usepackage{dcolumn}
\usepackage{bm}

\usepackage{mathtools,amsmath,empheq,mathrsfs}
\usepackage{siunitx}
\usepackage{xcolor}
\usepackage{booktabs,multirow}

\makeatletter
\newcommand\citeprefix[2]{%
  \expandafter\def\csname bibprefix@#1\endcsname{#2}%
  \cite{#1}}
\def\BR@emitprefix#1{%
  \@ifundefined{bibprefix@#1}{}{\@nameuse{bibprefix@#1}}}
\def\BR@bibitem@lab[#1]#2{%
  \BR@savedbibitem[#1]{#2}\BR@emitprefix{#2}}
\def\BR@bibitem@nolab#1{%
  \BR@savedbibitem{#1}\BR@emitprefix{#1}}
\def\BR@bibitem{\@ifnextchar[{\BR@bibitem@lab}{\BR@bibitem@nolab}}
\AtBeginDocument{%
  \let\BR@savedbibitem\bibitem
  \let\bibitem\BR@bibitem}
\makeatother

\newcommand{\gulp}[1]{}

\newcommand{\fig}[1]{fig.~\ref{#1}}

\newcommand{\pwrap}[1]{\mathopen{}#1\mathclose{}\mathord{\vphantom{#1}}} 
\newcommand{\p}[1]{\pwrap{\left(#1\right)}}
\newcommand{\bq}[1]{\pwrap{\left[#1\right]}}
\newcommand{\Bq}[1]{\pwrap{\left\{#1\right\}}}
\newcommand{\bk}[1]{\pwrap{\left\langle#1\right\rangle}}

\newcommand{\ket}[1]{\pwrap{\left|#1\right\rangle}}
\newcommand{\abs}[1]{\left|#1\right|}
\newcommand{\eval}[1]{\left.#1\right|}

\newcommand{\dd}[2][]{\mathop{\mathrm{d}^{#1}#2}\nolimits}

\newcommand{\Op}{\mathcal{O}} 
\newcommand{\Ld}{\mathcal{L}} 
\newcommand{\vb}[1]{\mathbf{#1}} 
\newcommand{\uv}{\mathrm{uv}} 

\newcommand{\order}{\mathcal{O}}

\begin{document}


\begin{CJK*}{UTF8}{}
\CJKfamily{gbsn}

\title{Warm Inflation from Holography} 

\author{Raman Sundrum\,\orcidlink{0009-0004-7537-5357}\,}
\email{raman@umd.edu}
\author{Zhaohui Xu (许兆晖)\,\orcidlink{0009-0001-0473-1121}\,}%
\email{zhxu1226@umd.edu}
\affiliation{%
    Maryland Center for Fundamental Physics, Department of Physics, University of Maryland, College Park, MD 20742, USA
}%

\date{\today}

\begin{abstract}
Warm inflation with thermally induced primordial density fluctuations offers an intriguing alternative to standard inflation, yet robust predictions remain theoretically challenging. We show a controlled theory of warm inflation can arise from a strongly interacting thermal bath with a holographic description in 5D. We find a 5D geometry dual to a steady thermal state supported by slow-roll inflation with approximate 4D scale-invariance. We formulate the interacting quantum state without sensitivity to the pre-inflationary past, leading to well-defined cosmological correlators.
\end{abstract}

\maketitle

\end{CJK*}


\section{Introduction}

The origin of structure is an intriguing mystery at the heart of cosmology. In standard ``cold" inflation, quantum fluctuations of the scalar inflaton seed the primordial inhomogeneities. The prediction of nearly scale-invariant and Gaussian density perturbations has been verified in CMB data \cite{Planck:2018jri}, where future experiments \cite{
Alvarez:2014vva,SPHEREx:2014bgr,Camera:2014bwa,MoradinezhadDizgah:2017szk,MoradinezhadDizgah:2018ssw,Kogai:2020vzz,Euclid:2024yrr,
Loeb:2003ya,Cooray:2006km,Munoz:2015eqa,Meerburg:2016zdz,CosmicVisions21cm:2018rfq,Karagiannis:2019jjx,Castorina:2020zhz} targeting non-Gaussianity can reveal richer features.

Despite this success, the quantum nature of fluctuations is not yet established observationally.
Several phenomenological proposals have been made to test this standard paradigm \cite{Campo:2005sv,Maldacena:2015bha,Chen:2006nt,Green:2020whw}.
However, it is clearly important to construct alternative mechanisms and derive their observational implications. One of the simplest such options is thermal noise, leading to the idea of \emph{warm inflation} where the initial density fluctuations have a thermal origin \cite{Berera:1995wh,Berera:1995ie}.
There have been many model-building attempts to demonstrate concrete models of warm inflation
\cite{
Berera:1998px,Berera:1999ws,
Hall:2004zr,Bastero-Gil:2005klw,Chakraborty:2025yms,Berera:2025jbj,Ghoshal:2026vtp,Chakraborty:2026eep,
Bastero-Gil:2016qru,Bastero-Gil:2019gao,
Anber:2009ua,Visinelli:2011jy,Mishra:2011vh,Ferreira:2017lnd,Ferreira:2017wlx,Berghaus:2019whh,Kamali:2019ppi,DeRocco:2021rzv,Creminelli:2023aly,Berghaus:2024zfg,Broadberry:2025ggb}.
In particular, models built on pseudo-scalar couplings preserve the approximate shift-symmetry of the inflaton \cite{Anber:2009ua,Visinelli:2011jy,Mishra:2011vh,Ferreira:2017lnd,Ferreira:2017wlx,Berghaus:2019whh,Kamali:2019ppi,DeRocco:2021rzv,Creminelli:2023aly,Berghaus:2024zfg,Broadberry:2025ggb}
and thus avoid the thermal mass problem discussed in \cite{Yokoyama:1998ju}.
Still, it remains challenging to build a robust model of warm inflation due to the tension between weak couplings and fast relaxation towards thermal equilibrium, required for perturbative control with the minimal hydrodynamic degrees of freedom \cite{Yokoyama:1998ju,Moss:2006gt,Bastero-Gil:2012vuu,Laine:2021ego,Ghoshal:2026qio,Mojahed:2026brt}.
Furthermore, unlike in cold inflation where an interacting Bunch-Davies (BD) state, insensitive to pre-inflationary conditions, can be constructed perturbatively, the analogous thermal state of warm inflation with the same insensitivity has not been shown to exist.

In this paper, we will address both issues by studying warm inflation with a thermal bath of a strongly interacting conformal field theory (CFT) sector controlled by AdS/CFT duality \cite{Maldacena:1997re,Gubser:1998bc,Witten:1998qj}. Under the dual 5D effective field theory (EFT) of RS2 type \cite{Randall:1999vf}, we will show that there exists a geometry with 4D scale-invariance supported by energy injections from the UV, whose future horizon is regular and defines a temperature that can be much higher than the de Sitter temperature \(H/2\pi\). We will show how to robustly formulate the interacting quantum state of fluctuations to define correlators.

\section{I. Steady-state thermal de Sitter} \label{sec:background}


Our starting point is the Einstein-Maxwell theory in AdS that supports the Reissner-Nordstr\"om-AdS (RN-AdS) black brane solution:
\begin{subequations}\label{eq:RN-AdS}\begin{gather}
    \dd{s}^2 = \frac{-f(w) \dd{t}^2{} +\dd{x}^i \dd{x}^i{} +g(w) \dd{w}^2}{k^2 w^2},\\
    A_0(w) = A_{0\Delta} \p{1 -\frac{w^2}{w_h^2}},\label{eq:RN-AdS-A}\\
    f(w) = g^{-1}(w) = \p{1 -z^2} \p{1 +z^2 -2q^2 z^4},\\
    A_{0\Delta} = \frac{q}{kw_h} \sqrt{\frac{3}{\kappa_5}},\qquad
    \kappa_h = \frac{2\p{1 -q^2}}{w_h}, \label{eq:surface-gravity}
\end{gather}\end{subequations}
where the outer horizon sits at \(w_h\) with surface gravity \(\kappa_h\) and \(z\coloneq w/w_h\). The Hawking temperature at \(w_h\) is given by \(T_h=\kappa_h/2\pi\). \(q>0\) is a free parameter describing the electric charge density of the black brane with \(q^2<1\) ensuring that \(w_h\) is the outer horizon. The holographic dual of this describes a thermal bath with chemical potential at equilibrium of the dual CFT \cite{Maldacena:1997re,Witten:1998zw,Chamblin:1999tk,Cvetic:1999ne}. Existing holographic hydrodynamic studies demonstrate fast relaxation on this background at a rate of \(\order(T_h)\) away from the extremal \(q=1\) \cite{Horowitz:1999jd,Kovtun:2005ev,Withers:2018srf,Jansen:2020hfd}.

Consider deforming the geometry with \(\dd{x}^i \dd{x}^i \to e^{2Ht} \dd{x}^i \dd{x}^i\) and generic \(f(w)\), \(g(w)\). This gives the most generic ansatz invariant under the scale transformation \(x\mapsto\lambda x\), \(t\mapsto t-H^{-1} \log\lambda\). The \(w0\) component of the Einstein equation then implies
\begin{equation}\label{eq:Einstein-w0}
    R_{w0} = 3Hf'/2f = \kappa_5 T_{w0}.
\end{equation}
With only the gauge field, the scale-invariant ansatz has \(T_{w0}=0\) and \eqref{eq:Einstein-w0} trivializes the geometry to a warped product, expected from the 4D dual picture as a steady-state thermal bath cannot be sustained in de Sitter without an external source of energy. Now add a Higgs field:
\begin{equation}
    \delta\Ld_5 = -\abs{\p{\nabla_M +ig_5 A_M} \Phi}^2 -V_\Phi(\Phi).
\end{equation}
The scale-invariant ansatz is \(A_{0,w}=A_{0,w}(w)\), \(\Phi=\Phi(w)\). In unitary gauge \(\Phi=\Phi^*>0\), the \(w0\) component of the stress tensor becomes
\begin{align}\label{eq:Tw0}
    T_{w0} &= M^2 A_w A_0,&
    M(w) &\coloneqq \sqrt{2} g_5 \Phi(w).
\end{align}
\(T_{w0}\ne0\) requires both \(A_0\) and \(M\) to be nonzero. For now, we assume that \(A_0\) and \(\Phi\) have nonzero AdS boundary values from a source outside the CFT and discuss the source in Part \hyperref[sec:source-inflaton]{III}. The full setup is shown in \fig{fig:schematic} (left).

\subsection{Universal near-horizon limit}

Na\"ively, one would like a perturbative expansion of the geometry around RN-AdS for small \(H\). This expansion fails to be uniform because the fixed-\(w\) local expansion rate \(H/\sqrt{-g_{00}}\) blows up at the horizon for any nonzero \(H\). To see its effect, consider working with the proper \(y\) coordinate and the most generic scale-invariant ansatz
\begin{equation}\label{eq:scale-invariant-ansatz}
    \dd{s}^2 = -a^2(y) \dd{t}^2{} +b^2(y) e^{2Ht} \dd{x}^i \dd{x}^i{} +\dd{y}^2,
\end{equation}
where RN-AdS has \(a\to\kappa_h y\), \(b\to1\) with \(H=0\) near the horizon, taken to be \(y=0\). The local expansion rate \(H/a\) enters the \(T{^y}_y +T{^0}_0\) Einstein equation:
\begin{equation}
    \frac{b''}{b} +\frac{2b'^2}{b^2} +\frac{a'b'}{ab} -\frac{3H^2}{a^2} = 4k^2 -\frac{\kappa_5}{3} \p{ 2V_\Phi +\frac{A_0'^2}{a^2}}.
\end{equation}
For \(A_0(y)\) and \(\Phi(y)\) regular near the horizon, the RHS is finite as \(y\to0\), while the LHS contains a singularity from \(H^2/a^2\) that cannot be canceled with \(b\to 1\). By still demanding regularity at the future horizon, we must have \(a\to\kappa_h y\) for some \(\kappa_h\), and the singularity can only be canceled if \(b\to (y/y_*)^\alpha\) with \(\alpha = H/\kappa_h\). Substituting this into the equation of motion (EoM) of \(A\) and \(\Phi\) and keeping only the regular solution at the future horizon, the full near-horizon solution is
\begin{subequations}\label{eq:exact-near-horizon}\begin{gather}
    a(y) \to \kappa_h y,\qquad
    b(y) \to (y/y_*)^\alpha,\\
    A_0(y) \to A_{0h} \p{1 +\frac{M^2_h}{6\alpha} y^2},\qquad
    \Phi(y) \to \Phi_h,\label{eq:exact-near-horizon-mat}
\end{gather}\end{subequations}
with \(M_h=\eval{M}_{y=0}=\sqrt{2}g_5\Phi_h\). The Einstein equation \eqref{eq:Einstein-w0} further relates \(\kappa_h\) to the matter fields:
\begin{equation}\label{eq:LO-matching-master-eq-1}
    \alpha = \frac{H}{\kappa_h} = \p{1 +\frac{\kappa_5 M^2_h A_{0h}^2}{3H^2}}^{-1}.
\end{equation}
In the limit \(\alpha\to 0\), \eqref{eq:exact-near-horizon} reduces to the near-horizon limit of RN-AdS, but non-uniformly in \(y\). Another nontrivial check is the \(M_h A_{0h}\to 0\) limit, where \(\alpha\to1\) and \eqref{eq:exact-near-horizon} recovers the near-horizon limit of AdS\(_5\) with dS\(_4\) slicing. A more detailed derivation showing the uniqueness of the solution can be found in Appendix \hyperref[app:near-horizon]{A}.

\begin{figure}
    \centering
    \includegraphics[height=0.45\linewidth]{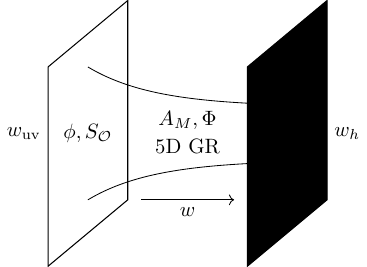}\hspace{2em}
    \includegraphics[height=0.45\linewidth]{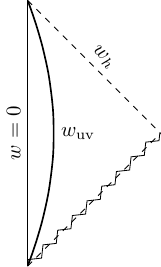}
    \caption{(\emph{Left}) The schematic diagram of the setup with a black brane at \(w_h\) and a UV brane at \(w_{\text{uv}}\). The bulk matter fields are a gauge field \(A_M\) and a Higgs field \(\Phi\), while the inflaton \(\phi\) and a tadpole term \(S_\Op\) live on the UV brane, sourcing \(A_0\) and \(\Phi\) respectively. (\emph{Right}) The Penrose diagram of the 5D geometry. The dashed line denotes the regular future horizon at \(U=0\) and the zigzag line denotes the infinite-past singularity at \(V=0\).}
    \label{fig:schematic}
\end{figure}

The global structure of the near-horizon geometry becomes clearer if one performs the coordinate transformation \(U,V \coloneqq y e^{\mp\kappa_h t}\), giving:
\begin{equation}\label{eq:near-horizon}
    \dd{s}^2_h = \dd{U} \dd{V}{} +(V/y_*)^{2\alpha} \dd{x}^i \dd{x}^i.
\end{equation}
In these new coordinates, the \(y=0\) coordinate singularity becomes two null surfaces \(U=0\) and \(V=0\). The future null surface \(U=0\) is non-singular as assumed, but the past null surface \(V=0\) is singular for \(0<\alpha<1\). Note that even though the near-horizon solution is only derived from regularity at the future horizon, it still robustly predicts the \(V=0\) singularity because the scale transformation relates the spacetime at \(UV=\text{constant}\). The full Penrose diagram is shown in \fig{fig:schematic} (right).
We thus see that this cosmology has a past singularity unlike de Sitter which is past-eternal.
Nonetheless, we will show in Part \hyperref[sec:bunch-davies]{II} that observables on a properly prepared physical quantum state are insensitive to it.

Meanwhile, with a smooth future horizon, the Hawking temperature remains well-defined. Since \(b(y)\) approaches zero more slowly than \(a(y)\) as \(y\to0\) for \(0<\alpha<1\), the deformation does not affect the blue-shifted modes at the horizon at leading order (LO). The standard analytic continuation for positive-frequency modes across the horizon then predicts the exact Hawking temperature \(T_h=\kappa_h/2\pi\) \citeprefix{Jacobson:2003vx}{For a review, see }. However, for \(\alpha\ne0,1\), the \(V=0\) surface is not a Killing horizon, obstructing the standard construction of a thermal-equilibrium state satisfying the Kubo-Martin-Schwinger relation \footnote{Note that the near-horizon geometry cannot be Wick-rotated to Euclidean as the Ricci tensor near the horizon has the structure \(R_{MN}=n_M n_N\) where \(n_M\) is null.}. This is expected as the thermal bath receives energy injection from \(T_{w0}\ne0\), giving rise to a nonequilibrium steady state.

\subsection{Global solution in high-temperature limit}

After resolving the divergence, one can now consider the small \(H\) approximation where the global solution is a small deformation of the RN-AdS metric \eqref{eq:RN-AdS} except near the horizon. Since the only two physical scales in the problem are \(H\) and the horizon temperature \(T_h\sim \kappa_h\), the dimensionless expansion parameter is \(\alpha=H/\kappa_h\). In particular, given that the energy injection must balance the dilution from Hubble expansion, the departure from thermal equilibrium in the steady state must be \(\le\order(\alpha)\) for \(\alpha\ll1\). By checking either the Einstein equation \eqref{eq:Einstein-w0} and \eqref{eq:Tw0} or the near-horizon solution \eqref{eq:exact-near-horizon} for the gauge field, a consistent expansion also requires \(M^2 = \order(\alpha)\). Given this, at \(\order\p{\alpha^0}\), the solution should reduce to the RN-AdS metric everywhere away from the horizon:
\begin{subequations}
    \begin{empheq}[left={\empheqlbrace}]{align}
        & f(w) = f^{(0)}(w) +\order(\alpha),\\
        & A_0(w) = A_0^{(0)}(w) +A_{0h} +\order(\alpha),\label{eq:matching-A0}\\
        & A_{0h} = \frac{1-q^2}{3q^2} A_{0\Delta} +\order(\alpha),\label{eq:matching-Ah-ADelta}
    \end{empheq}
\end{subequations}
where \(f^{(0)}(w)\), \(A_0^{(0)}(w)\) are from the RN-AdS solution \eqref{eq:RN-AdS}. Note that even at \(\order\p{\alpha^0}\), a constant term \(A_{0h}\) must be added to \(A_0(w)\) as can be seen from \eqref{eq:Einstein-w0} and \eqref{eq:Tw0} combined with the \(w\) component of the Maxwell equation
\begin{align}\label{eq:LO-matching-proca}
    3H A_0' &= \frac{f M^2 A_w}{k^2 w^2},& \text{giving}\quad
    \frac{f'}{2k^2w^2} = \kappa_5 A_0 A_0'.
\end{align}
Finally, since the \(\alpha\to0\) limit of both the global and the near-horizon solution must agree for any finite \(y\), consider fixed \(0<ky\ll 1\) and take the \(\alpha\to0\) limit where \eqref{eq:exact-near-horizon-mat} gives the \(\order\p{\alpha^0}\) gauge field up to \(\order\p{y^2}\). Matching this to the near-horizon limit of \eqref{eq:matching-A0} gives
\begin{equation}\label{eq:LO-matching-master-eq-2}
    M_h^2 = 36\alpha q^2k^2 +\order\p{\alpha^2}.
\end{equation}
Together with \eqref{eq:LO-matching-master-eq-1}, this fixes both the temperature and the chemical potential of the thermal bath by the horizon values of \(\Phi\) and \(A_0\). These IR values are further determined by their AdS boundary conditions in the UV.

Given \(q^2<1\), \eqref{eq:LO-matching-master-eq-2} implies a critical \(M_{hc}\coloneqq 6\sqrt{\alpha} k\). For \(M_h>M_{hc}\), the near-horizon solution \eqref{eq:exact-near-horizon} must be matched to the \emph{inner} horizon of RN-AdS. \eqref{eq:LO-matching-master-eq-2} continues to hold if we redefine \(w_h\) as the location of the inner horizon with the surface gravity given by replacing \(1-q^2\) with \(q^2-1\) in \eqref{eq:surface-gravity}.
In this regime, the bulk extends from the horizon at \(w=w_h\) to \(w\to\infty\) where the singularity sits. Clearly, this does not have a CFT interpretation in the UV. Therefore, in the rest of this paper, we will remain in the sub-critical \(M_h<M_{hc}\) regime \footnote{The geometry at critical \(M_h=M_{hc}\) is an AdS\(_2\) throat:
\begin{gather*}
    \dd{s}_c^2 = -\frac{\kappa_h^2}{12k^2} \sinh^2\sqrt{12}ky\,\dd{t}^2{} +\dd{x}^i \dd{x}^i{} +\dd{y}^2,\\
    A_0(y) = \frac{\kappa_h/k}{\sqrt{12\kappa_5}}\cosh\sqrt{12}ky,
\end{gather*}
which still lacks a CFT\(_4\) interpretation.}.

\section{II. The Regular Thermal State} \label{sec:bunch-davies}

In Part \hyperref[sec:background]{I}, we established the existence of a classical 5D solution as the dual to a steady-state thermal bath in dS\(_4\). It remains questionable whether an interacting quantum field theory in 5D, dual to a 4D CFT with \(1/N_c\) corrections, is well-defined on this background, especially with the past singularity in \eqref{eq:near-horizon}. In this part, we will show that there is a generalization of the BD vacuum state, where late-time physical observables are insensitive to the singularity at \(V=0\). This can be understood intuitively in the dual 4D picture: consider tracking a mode with fixed comoving momentum over time. Since the energy injection from the external source is only supported below a characteristic energy \(E_c\sim T_h\gg H\), in the very far past before the mode redshifts down to \(E_c\), it is not yet affected by the injection. It is then natural to take it to be in the Minkowski vacuum in the far past. Furthermore, just like in standard inflation, this choice is an attractor even if warm inflation is set up at a finite past \(t_0\) that cuts off the singularity. Given this, we define the \emph{regular thermal state} to be the quantum state where comoving modes are in the Minkowski vacuum when sufficiently blueshifted in the past. This heuristic argument then implies that any observables at finite \(k\) should not be sensitive to the past singularity at \(t\to-\infty\).

We now give a formal proof of such insensitivity. Since the singularity is inside the near-horizon region, we will treat \eqref{eq:near-horizon} as the exact background spacetime and consider in-in correlators in it.
The insensitivity is then ensured by an emergent symmetry near the horizon given by \(U\mapsto U+\xi\). Denote the corresponding quantum operator as \(P_U\). Note that \eqref{eq:near-horizon} is conformally flat with
\begin{subequations}\begin{gather}
    W \coloneqq \begin{cases}
        y_*^{2\alpha}V^{1-2\alpha}/(1-2\alpha), & \alpha\ne1/2\\
        y_* \log(V/y_*), & \alpha=1/2,
    \end{cases}\\
    \dd{s}_h^2 = [V(W)/y_*]^{2\alpha} \p{\dd{U}\dd{W} +\dd{x}^i\dd{x}^i}.
\end{gather}\end{subequations}
This means that in the \(V\to0\) limit, the free field equations at fixed comoving momenta reduce to the massless Minkowski field equations. The free regular thermal state \(\ket{0}\) is thus the unique state satisfying \(P_U\ket{0}=0\) with all other states having \(\bk{P_U}>0\).
Now consider turning on interactions for a finite interval \(V\in (V_\epsilon,V_{\infty})\) and denote \(\mathcal{S}\coloneqq\mathcal{U}(V_{\infty},V_\epsilon)\), where \(\mathcal{U}(V',V)\) is the \(V\)-evolution from \(V\) to \(V'\). The symmetry now implies \([P_{U0},\mathcal{S}]=0\), where \(P_{U0}\) is \(P_U\) in the free theory. Consequently, we expect
\begin{equation}\label{eq:TBD-identity}
    \mathcal{S}\ket{0} = \ket{0} \bk{0|\mathcal{S}|0} = e^{i\phi(V_\infty,V_\epsilon)} \ket{0}
\end{equation}
for some phase \(\phi\). We can now prove that any in-in correlators between \(V_\epsilon<V<V_{\infty}\) are insensitive to \(V=0\): consider generic in-in correlators
\begin{gather}\label{eq:in-in-corr}
    \bk{\Op}_{\text{in-in}} = \bk{0|\mathcal{U}^\dagger (V_{\min},V_\epsilon) \Op_I \mathcal{U}(V_{\min},V_\epsilon)|0},\\
    \Op_I \coloneqq \prod_{k=1}^n \mathcal{U}^\dagger(V_k,V_{\min}) \Op_k \mathcal{U}(V_k,V_{\min})
\end{gather}
with \(V_{\min}=\min V_k\). Using \eqref{eq:TBD-identity}, we can rewrite \eqref{eq:in-in-corr} as
\begin{equation}\label{eq:in-in-corr-2}
    \bk{\Op}_{\text{in-in}} = \bk{0|\mathcal{U}(V_\infty,V_{\min}) \Op_I \mathcal{U}^\dagger(V_\infty,V_{\min})|0}.
\end{equation}
This expression is now explicitly independent of the time-evolution at any \(V<V_{\min}\), in particular \(V_\epsilon<V_{\min}\), showing that \emph{local in-in correlators have no sensitivity to the singularity}. In Appendix \hyperref[app:singularity]{B}, we will show how the choice of this thermal state is implemented directly in the perturbative diagrams and demonstrate this insensitivity diagrammatically. Furthermore, even with the exact \(U\)-translation isometry broken by \(\order(y^2)\) corrections to the near horizon geometry, we will show in Appendix \hyperref[app:singularity]{B} that the insensitivity remains true as the emergent symmetry becomes increasingly better as \(UV=y^2\to0\).

It should be emphasized that such insensitivity is only true for our regular thermal state: a generic state has \(\bk{P_U}>0\) and can mix into other states through \(\mathcal{S}\) in a way dependent on \(V_\epsilon\) that, in general, becomes singular as \(V_\epsilon\to0\). Such sensitivity has been studied in \cite{Papadopoulos:2002bg}, where it is found that a bulk contact scalar operator \(\Psi^n\) can contribute to the \(n\)-pt correlator with a factor
\begin{equation}
    \int_0 V^{1 -3\alpha(n-2)/2} \dd{V}
\end{equation}
sensitive to \(V=0\) for \(n-2\ge4/(3\alpha)\). For such irregular states, the 5D EFT therefore cannot be extended beyond dimension \(\Delta_{\max}\sim\alpha^{-1}\) while remaining insensitive to the pre-inflationary initial condition.

\section{III. Energy injection from inflation} \label{sec:source-inflaton}

We now introduce the UV brane with an inflaton as the physical source of energy for the thermal bath, compatible with 4D diffeomorphism required by localized 4D gravity. The UV brane is placed at \(w=w_{\text{uv}}\) with the local expansion rate \(H\), i.e. \(f(w_\uv) = k^2w_\uv^2\). For simplicity, we will further assume \(w_\uv \ll w_h\) (\(\kappa_h\ll k\)) so that the UV brane sits within the asymptotic AdS\(_5\) regime with \(kw_\uv\to 1\). In this regime, the IR physics is conformal up to the only two IR scales \(H\) and \(\kappa_h\). In particular, IR effects can only depend on \(k,\kappa_5,g_5^2\) and \(M_h^2\) through the following three dimensionless quantities:
\begin{align}
    \kappa_5 k^3 &\eqqcolon \p{\frac{N_c}{2\pi}}^{-2},&
    g_5^2 k &\eqqcolon r_J^2\p{\frac{N_c}{2\pi}}^{-2},&\frac{M_h^2}{k^2},
\end{align}
where \(N_c\) defines the effective number of holographic ``colors", \(r_J\gtrsim\order(1)\) is the ratio between the overall number of the degrees of freedom of the CFT and its charged content, and \(M_h^2/k^2\) measures the scaling dimension of \(A_M\) near the thermal scale (the horizon in 5D).

The boundary condition that supplies nonzero \(\Phi\) and \(A_0\) profiles while preserving the approximate shift symmetry of the inflaton is
\begin{subequations}
    \begin{empheq}[left={\empheqlbrace}]{align}
        & \Phi(w_\uv) = \Phi_\uv = k^{\Delta_\Phi-5/2} S_{\Op},\\
        & g_5 A_\mu(w_\uv) = \frac{1}{F_\phi} \nabla_\mu\phi.\label{eq:bc-A}
    \end{empheq}
\end{subequations}
Here \(S_{\Op}\) is a constant that can be determined from \(M_h^2\) and from \(q^2\) using the equilibrium equation \eqref{eq:LO-matching-proca}. In the dual 4D picture, this corresponds to the following deformation of the CFT in the UV:
\begin{equation}
    \delta\Ld = \frac{1}{F_\phi} \nabla_\mu\phi J^\mu +S^*_\Op \Op +S_\Op \Op^\dagger,
\end{equation}
where \(J^\mu\), \(\Op\) are CFT primaries dual to \(A_\mu,\Phi\) respectively. \(\Op\) has scaling dimension \(\Delta_\Phi\) and is charged under the global symmetry associated with \(J^\mu\).
\eqref{eq:bc-A} introduces two new scales \(F_\phi\) and \(\dot\phi_b\) into the problem, both of which are formally assumed to be \(\order\p{\alpha^0}\) in the \(\alpha\) expansion.
Models with similar structures have been widely considered both in the context of warm inflation as pseudo-scalar couplings \cite{Anber:2009ua,Visinelli:2011jy,Mishra:2011vh,Ferreira:2017lnd,Ferreira:2017wlx,Berghaus:2019whh,Kamali:2019ppi,DeRocco:2021rzv,Creminelli:2023aly,Berghaus:2024zfg,Broadberry:2025ggb,
Laine:2021ego,Ghoshal:2026qio,Mojahed:2026brt} and in cosmological collider physics as chemical potentials \cite{Barnaby:2011vw,Chen:2018xck,Adshead:2018oaa,Wang:2019gbi,Wang:2020ioa,Bodas:2020yho,Tong:2022cdz,Bodas:2024hih,Bodas:2025vpb,Sundrum:2026ghf}.

The back-reaction from the gauge field modifies the EoM of the inflaton as
\begin{align}\label{eq:inflaton-EoM}
    -\Box_4\phi +V'_{\text{sr}}(\phi) &= \eval{\frac{\nabla^\mu F_{\mu w}}{g_5F_\phi \sqrt{g_{ww}}}}_{\uv}.
\end{align}
When applied to the inflaton background \(\phi_b\) with slow-roll assumptions, we have
\begin{align}
    3H\dot\phi_b +V'_{\text{sr}}(\phi_b)
    &= \eval{\frac{3H A_0'}{g_5F_\phi \sqrt{g_{ww}}}}_\uv
    \eqqcolon -\gamma_b \dot\phi_b.
\end{align}
The friction \(\gamma_b\) on the background can be computed using the scale-invariant solution we found. By combining \eqref{eq:RN-AdS-A}, \eqref{eq:matching-A0} and \eqref{eq:bc-A}, at leading \(\order(\alpha)\) order, it is given by
\begin{subequations}\label{eq:bkg-friction}\begin{gather}
    \gamma_b = \frac{9\Sigma H}{2\p{1 -q^2}\vphantom{l}^3} \p{\frac{q\kappa_h}{r_J F_\phi} \frac{N_c}{2\pi}}^2  +\order\p{\alpha^2},\\
    \Sigma \coloneqq \frac{A_{0h}}{A_{0\uv}} = \frac{1-q^2}{1 +2q^2} +\order(\alpha). \label{eq:geo-def}
\end{gather}\end{subequations}
For \(q\) away from \(1\), \(\Sigma\) remains \(\order(1)\). Note that \eqref{eq:bkg-friction} has encoded the chemical screening mechanism discussed in \cite{Broadberry:2025ggb} through the \(\Sigma\) factor: in the dual picture, the bath develops a chemical potential \(\mu=g_5 \p{A_{0\uv}-A_{0h}}\), which screens the injected chemical potential \(g_5 A_{0\uv}\) and only leaves a fraction \(\Sigma\). For \(M^2/k^2,H/\kappa_h=\order(\alpha)\), \(\Sigma=\order(1)\) is expected as long as \(q\) is away from 1.

It is also of particular theoretical interest whether \(\gamma_b\gg H\) is possible as it may help solve the \(\eta\) problem. From \eqref{eq:bkg-friction}, since \(q/r_J\lesssim\order(1)\) and the interacting scale \(F_\phi\) should be much higher than \(T_h\sim\kappa_h\) for EFT validity, \(\gamma_b\gg H\) is possible only with \(N_c\gg1\).

Our 5D analysis can be summarized by matching to a purely 4D phenomenological model of warm inflation. Here we list the energy density \(\rho\), pressure \(p\) and the charge density \(n\) in terms of \(\kappa_h\) and \(q\) at \(\order\p{\alpha^0}\) \cite{Chamblin:1999tk,Cvetic:1999ne}:
\begin{subequations}\label{eq:rho-p-n}\begin{gather}
    \rho = 3p = \frac{3}{32} \p{\frac{N_c}{2\pi}}^2 \frac{1+2q^2}{\p{1-q^2}^4} \kappa_h^4,\\
    n = \frac{\sqrt{3}}{4r_J} \p{\frac{N_c}{2\pi}}^2 \frac{q}{\p{1-q^2}^3} \kappa_h^3.
\end{gather}\end{subequations}
They can be extracted from the near-boundary RN-AdS geometry insensitive to the near-horizon region.
From 4D considerations, the equilibrium \(\rho\) and \(n\) are determined from balancing Hubble dilution against the source:
\begin{subequations}
    \begin{empheq}[left={\empheqlbrace}]{align}
        & \nabla_\mu T^{\mu 0} = 3H(\rho +p) = -\eval{\tfrac{\dot\phi_b \nabla^\mu F_{\mu w}}{g_5F_\phi \sqrt{g_{ww}}}}_{\uv} = \gamma_b \dot\phi_b^2,\\
        & \nabla_\mu J^\mu= 3Hn = -\eval{\tfrac{\nabla^\mu F_{\mu w}}{g_5\sqrt{g_{ww}}}}_{\uv} = \gamma_b F_\phi \dot\phi_b.
    \end{empheq}
\end{subequations}
It is straightforward to verify these relations from \eqref{eq:bkg-friction} and \eqref{eq:rho-p-n}. These relations can be used to derive constraints from the slow-roll requirement \cite{Berera:1995wh,Berera:1995ie}
\begin{equation}\label{eq:slow-roll-0}
    \epsilon_H \coloneqq -\frac{\dot H}{H^2} = \frac{\dot\phi_b^2 +(\rho +p)}{2M_4^2H^2} \ll 1.
\end{equation}
Expressing \(\dot\phi_b,\rho,p\) in terms of IR quantities \(q,\kappa_h\) gives
\begin{equation}\label{eq:slow-roll}
    \max\Bq{r_J F_\phi/q,N_c T_h} \sim \alpha \sqrt{\epsilon_H} M_4 \ll \alpha M_4.
\end{equation}
\(T_h\gg H\) thus requires the interacting scale \(F_\phi \ll M_4\), implying that the 4D model requires UV completion somewhat below the 4D Planck mass \(M_4\). The non-renormalizability of the chemical potential interaction \(\nabla_\mu\phi J^\mu/F_\phi\) also requires the CFT to be cut off at \(k\lesssim F_\phi\) to avoid large UV effects near the UV brane.

\section{Discussion}

We have established a 5D geometry holographically dual to 4D warm inflation with scale-invariance. Unlike 4D de Sitter, this geometry possesses a null-like singularity in the infinite past. We nevertheless show that there is a natural regular state that generalizes the Bunch-Davies initial condition of cold inflation, such that late-time observables are insensitive to the singularity. In our setup, we find that a thermal friction \(\gamma_b \gg H\) within EFT control is possible with \(N_c\gg1\) in the dual CFT.

In upcoming work, we will study the power spectrum and non-Gaussianity from our framework and demonstrate that the non-Gaussianity can be viable and distinguishable from cold inflation. It is also of interest to UV-complete the non-renormalizable chemical potential interaction in the model, especially for the \(\gamma_b\gg H\) regime that favors a low non-renormalizable scale \(F_\phi\), for a more complete description up to the Planck scale.

\begin{acknowledgments}
    We thank Anson Hook, Edward Broadberry and Sagnik Mondal for helpful discussions. This work was supported by NSF grant PHY-2514660 and by the Maryland Center for Fundamental Physics.
\end{acknowledgments}

\bibliography{main}

\makeatletter
\close@column@grid
\clearpage
\twocolumngrid
\makeatother

\appendix

\section{Appendix A: Near-horizon universality} \label{app:near-horizon}

\setcounter{equation}{0}
\renewcommand{\theequation}{A\arabic{equation}}

In this section, we will show that under the assumption of scale-invariance and regular future horizon, there is a universal near-horizon solution to the Einstein-Maxwell-Higgs theory given by \eqref{eq:scale-invariant-ansatz} with
\begin{subequations}\label{eq:exact-near-horizon-solution}\begin{gather}
    a(y) = \kappa_h y\bq{1 +\order\p{y^2}},\\
    b(y) = (y/y_*)^\alpha \bq{1 +\order\p{y^2}},\\
    A_0(y) = A_{0h} \bq{1 +\frac{M^2_h}{6\alpha} y^2 +\order\p{y^4}},\label{eq:S-matter-near-horizon-A}\\
    A_y(y) = \frac{A_{0h}}{\kappa_h y} \bq{1 +\order\p{y^2}},\\
    \Phi(y) = \Phi_h \bq{1 +\order\p{y^2}},
\end{gather}\end{subequations}
\(M_h\coloneqq \sqrt{2}g_5\Phi_h\), and
\begin{equation}
    \alpha = \frac{H}{\kappa_h} = \p{1 +\frac{\kappa_5 M^2_h A_{0h}^2}{3H^2}}^{-1}.
\end{equation}

For the most generic scale-invariant ansatz \eqref{eq:scale-invariant-ansatz} for the metric with \(A_{0,y}=A_{0,y}(y)\), \(\Phi=\Phi(y)\) and \(\Phi=\Phi^*>0\) in unitary gauge, there are four independent Einstein equations, three of which can be replaced by the EoM of \(A_M\) and \(\Phi\), giving
\begin{subequations}\label{eq:S-EMH}\begin{align}
    3H\p{\frac{a'}{a} -\frac{b'}{b}} = \kappa_5 M^2 A_yA_0,\label{eq:S-Einstein-y0}\\
    -3HA_0' +a^2 M^2 A_y = 0,\label{eq:S-Maxwell-y}\\
    -\partial_y \p{\frac{b^3}{a} A_0'} +\frac{b^3}{a} M^2A_0 = 0,\label{eq:S-Maxwell-0}\\
    \partial_y\p{ab^3\Phi'} -ab^3 g_5^2 \p{A_y^2 -\frac{A_0^2}{a^2}} \Phi = \frac{1}{2} ab^3 V_\Phi',\label{eq:S-scalar-EoM}
\end{align}\end{subequations}
where \(M^2\coloneqq 2g_5^2\Phi^2\). We are interested only in the near-horizon limit \(y\to0\). For this, we consider the Gaussian null coordinates given by
\begin{subequations}\begin{gather}
    v \coloneqq t +\int^y \frac{\dd{y}}{a(y)},\qquad
    \rho \coloneqq \int_0^y a(y) \dd{y},\\
    \dd{s}^2 = -F(\rho) \dd{v}^2 +2\dd{v} \dd{\rho}{} +S^2(\rho) e^{2Hv} \dd{x}^i \dd{x}^i,\\
    F(\rho)\coloneqq a^2(y),\qquad
    S(\rho) \coloneqq b(y) e^{-H\int^y \dd{y}/a(y)}.
\end{gather}\end{subequations}
The future horizon is now at \(\rho=0\) where \(F(0)=0\). Regularity of the spacetime at \(\rho=0\) requires \(F(\rho),S(\rho)\) to be smooth and bounded at \(\rho=0\) with \(S(0)>0\).
When translated back to the \((y,t,\vb{x})\) coordinates, smoothness of \(F\) up to second-order derivatives implies
\begin{equation}
    a'(y),\quad\frac{a''(y)}{a(y)}<\infty,\quad \text{or } a(y) = \kappa_h y \bq{1 +\order\p{y^2}}
\end{equation}
for arbitrary \(\kappa_h>0\). Substituting this into \(S(\rho)\), \(0<S(\rho)<\infty\) then implies
\begin{equation}
    b(y) = (y/y_*)^\alpha \bq{1 +\order\p{y^2}},\qquad \alpha=\frac{H}{\kappa_h}.
\end{equation}

Now consider the matter fields. Under the unitary gauge, regularity at the future horizon requires
\begin{equation}
    \Phi,\quad A_v = A_0,\quad A_\rho = \frac{1}{a} \p{A_y-\frac{A_0}{a}}
\end{equation}
to be smooth and bounded at the horizon. First notice that \eqref{eq:S-Maxwell-y} implies
\begin{equation}
    A_y = \frac{3\alpha A_0'}{\kappa_h M^2 y^2} \bq{1 +\order\p{y^2} },\qquad y\to0.
\end{equation}
Consistency with \(A_\rho <\infty\) requires
\begin{subequations}\begin{gather}
    A_0 = A_{0h} \bq{1 +\frac{1}{3\alpha} \int_0^y M^2(y) y\dd{y}{} +\order\p{y^4}},\\
    A_y = \frac{A_{0h}}{\kappa_h y} \bq{1 +\order\p{y^2}}.
\end{gather}\end{subequations}
Compared with \eqref{eq:S-Maxwell-0}, this singles out one branch of the solution with the other branch given by
\begin{equation}
    A_0 \sim \begin{dcases}
        y^{2-3\alpha}, & \alpha\ne2/3\\
        \log y, & \alpha=2/3,
    \end{dcases}\qquad
    A_y\sim y^{-1-3\alpha},
\end{equation}
which fails to satisfy \(A_\rho<\infty\). Similarly, \(\Phi(0)=\Phi_h<\infty\) selects the solution to \eqref{eq:S-scalar-EoM} with \(\Phi=\Phi_h\bq{1 +\order\p{y^2}}\) over the other branch with \(\Phi\propto y^{-3\alpha}\), improving the estimate for \(A_0\) to \eqref{eq:S-matter-near-horizon-A}. Finally, plugging all results into \eqref{eq:S-Einstein-y0} gives
\begin{equation}
    \alpha^{-1} - 1 = \frac{\kappa_5 M^2_h A_{0h}^2}{3H^2}.
\end{equation}
This shows that the regularity at the future horizon selects a unique branch of the near-horizon solution.

\section{Appendix B: Singularity insensitivity in diagrams} \label{app:singularity}

\setcounter{equation}{0}
\renewcommand{\theequation}{B\arabic{equation}}

In this section, we provide an alternative proof of singularity insensitivity by inspecting the perturbation series. Our starting point is the near-horizon geometry \eqref{eq:near-horizon} with \(y_*=1\) for simplicity. We first derive the scalar Feynman propagator from the Klein-Gordon equation:
\begin{equation}
    \p{-4\partial_U\partial_V -6\alpha V^{-1}  \partial_U -V^{-2\alpha}\partial_i^2 +m^2}\Psi = 0.
\end{equation}
The normalized scalar mode function is given by
\begin{gather}
    \psi_{\vb{p},p_U} = \frac{V^{-3\alpha/2}}{\sqrt{2p_U}} e^{i\vb{p}\cdot\vb{x} +ip_U U -i(p^2W +m^2V)/4p_U}.
\end{gather}
The regular thermal state requires that the modes with \(p_U>0\) multiply the annihilation operators. Under this choice, the Feynman propagator admits a Schwinger-like representation:
\begin{widetext}
\begin{align}\label{eq:S-Feynman-propagator}
    G_F(P',P) &= e^{-3\pi i/4} \bq{\frac{r_V}{(VV')^\alpha}}^{3/2} \int_0^\infty \frac{\dd{\tau}}{(4\pi\tau)^{5/2}} \exp\bq{i\frac{(U'-U)(V'-V) +r_V \p{\vb{x}'-\vb{x}}^2 +i\epsilon}{4\tau} -i\p{m^2 -i\epsilon}\tau},
\end{align}
\end{widetext}
where \(P=(U,V,\vb{x})\), \(r_V\coloneqq(V'-V)/(W'-W)\). The generalization to spinning fields is straightforward.

Now consider some connected Feynman diagram contributing to some spacetime in-in correlators. At the \(k\)th vertex, integrating out \(U_k\) generates a \(\delta\)-function (or its derivatives) enforcing
\begin{equation}
    K_{U,k} \coloneqq 
    \sum_{i=1}^{E_k} \frac{V_{ki}-V_k}{4\tau_{ki}} = 0,
\end{equation}
where the sum is over all edges connected to the vertex. \(V_k\) is thus always between the minimum and maximum of all \(V_{ki}\) of vertices it connects to. Consequently, any correlators depend only on the spacetime between \(V_{\min}\) and \(V_{\max}\) of the boundary points.
We thus proved that \emph{to all orders in the perturbation series, local in-in correlators under the near-horizon geometry \eqref{eq:near-horizon} are insensitive to the singularity}.

While both the formal proof and the diagrammatic proof rely on an exact \(U\)-translation symmetry that is violated by \(\order\p{y^2}\) corrections to the near-horizon solution, one can nevertheless show that the \(V=0\) insensitivity remains true given that the violation becomes small as \(y\to0\). Schematically, one can integrate out everything outside \(-y_*^2<UV<y_*^2\) with \(y_*\) sufficiently small such that the LO near-horizon approximation works inside the remaining space. In this case, the \(U\)-translation is only broken by the boundary and the \(U_k\)-integral produces a \(\operatorname{sinc}\) function with its central lobe supported over
\begin{equation}
    V_k \gtrsim \frac{\sum_{i=1}^{E_k} V_{ki}/4\tau_{ki}}{\sum_{i=1}^{E_k} 1/4\tau_{ki} +\order(1) y_*^{-2}}.
\end{equation}
Considering the simplest case when only one vertex with a contact interaction of scalars is approaching \(V\to0\), the \(V_k\) integral can receive contributions at \(V_k\ll V_{ki}\) when all \(\tau_{ki} \gg y_*^2V_{ki}/V_k\), which will be exponentially suppressed if any of the propagators are massive. Even if all propagators are massless, by rescaling all \(\tau_{ki} \eqqcolon \hat\tau_{ki}/V_k\) and completing the \(\vb{x}_k\)-integral, the \(V_k\) integral near \(V_k=0\) is given by
\begin{widetext}\begin{align}
    \int_0 \dd{V_k} V_k^{3\alpha} \hspace{-0.7em} \underbrace{V_k^{-1}}_{U_k\text{-integral}} \underbrace{\frac{1}{(r_V V_k)^{3/2}}}_{\vb{x}_k\text{-integral}} \prod_{i=1}^{E_k} \underbrace{V_k^{3/2}}_{\text{rescale }\tau_k} \underbrace{\p{\frac{r_V}{V_k^\alpha}}^{3/2}}_{\text{propagator}} \eval{\vphantom{\p{\frac{r_V}{V_k^\alpha}}^{3/2}}}_{V_k\to0}
    \sim \int_0 V_k^{-1 +3\alpha/2 +3\max\Bq{\alpha,1-\alpha}(E_k-1)/2}\dd{V_k},
\end{align}\end{widetext}
with additional \(\log V_k\) terms at \(\alpha=1/2\).
This integral converges at \(V_k=0\) for any \(E_k\ge1\), so the \(V=0\) insensitivity survives. This can be generalized to multiple vertices approaching \(V\to0\) uniformly as well as hierarchically. Generalization to spinning fields and derivative interactions is also possible using the null-index counting technique developed in \cite{Mukhopadhyay:2007vc}.




\end{document}